\documentclass[letterpaper,twocolumn,10pt]{article}
\usepackage{usenix2019_v3}

\usepackage{graphicx}
\usepackage{amsmath}
\usepackage{booktabs}
\usepackage{xspace}
\usepackage[dvipsnames]{xcolor}
\usepackage{subcaption}
\usepackage{comment}
\usepackage{multirow}
\usepackage{enumitem}
\usepackage{tikz}

\definecolor{steppink}{HTML}{F9D3E3}
\newcommand*{\circled}[1]{\tikz[baseline=(c.base)]\node[circle,fill=steppink,draw=black,line width=0.3pt,inner sep=0pt,minimum size=1.15em,font=\footnotesize] (c) {#1};}

\usepackage{listings}
\newcommand{\sys}{Uvac\xspace}

\begin{document}

\date{}

\title{\Large \bf \sys: Resource-Curve-Driven Predictive Scheduler for Agentic AI Sandboxes}

\author{
{\rm Nevena Stojkovic}\\
Stanford University
\and
{\rm Audrey Cheng}\\
Stanford University
\and
{\rm Christos Kozyrakis}\\
Stanford University
}

\maketitle

\begin{abstract}
AI agents execute multi-step tasks in sandboxes whose
memory demands vary over execution.
To reduce serving costs, cloud providers need to pack
sandboxes densely onto shared machines.
Existing schedulers either reserve memory for the worst
case, wasting capacity, or pack sandboxes by their
current usage, risking out-of-memory (OOM) kills.
We show that sandbox memory peaks
are short and that memory demand is partly predictable
from prior task executions and upcoming tool commands.
Based on these insights, we present \sys, a cluster
scheduler that exploits temporal variations in memory
demand to densely pack agent sandboxes.
\sys uses predicted memory demand over
time to guide placement, then refines
memory reservations during execution, reclaims memory
between turns, and manages CPU contention to meet
latency SLOs.
Across five agent workloads, \sys increases throughput
under latency SLOs by 43\% over the strongest baseline
with no OOM kills and is within 6\% of an oracle
with perfect memory predictions.
\end{abstract}

\section{Introduction}
\label{sec:intro}
AI agents are emerging as a new class of workloads that
execute complex, multi-step tasks through repeated interactions
with external tools and environments~\cite{yao2023react,wu2024autogen,google2026agentic,microsoftagentic,meta2026agentic}.
For example, a code optimization agent~\cite{yang2024sweagent,wang2025openhands} repeatedly invokes tools
to edit source files, compile code, analyze compilation errors,
and execute and profile programs.
The use of AI agents is growing rapidly: the share of GitHub
pull requests initiated by agents increased from 17\% to over
40\% between March and September 2026 ~\cite{githubOctoverse2026}.

To safely execute agent-generated actions, 
platforms
provision isolated execution environments, or \emph{sandboxes},
e.g., containers or virtual machines~\cite{firecracker,young2019gvisor,agentcgroup}.
An agent session may span multiple turns, composed of
a user request followed by rounds of agent reasoning
and tool execution.
Sandboxes must preserve the environment created by earlier
actions, including modified files, installed dependencies,
and, when required, running processes, both within and
across turns. These environments are being rapidly adopted at scale, with  E2B, an agent
sandbox platform, reporting over two billion sandbox starts
by October 2026~\cite{e2b2026}.

At this scale, platforms need to run many concurrent agents on limited amount of hardware resources. Thus, they need an efficient \emph{scheduler}.
However, efficiently scheduling agentic workloads is challenging. 
We characterize these workloads and observe that they combine statefulness of long-running services~\cite{borg,autopilot}
with the intermittent execution and varying resource
demands of short-lived serverless functions~\cite{serverless_wild}.

Our characterization reveals three properties that are
particularly important for scheduling.
(i) Sandboxes spend most of their time waiting for the
LLM to generate the next action and are active only
during short tool executions, allowing many sandboxes
to share a machine's CPUs. 
(ii) Sandboxes retain their memory even while waiting
for the LLM, making memory the main packing constraint 
during active turns. 
Long waits between user turns allow a platform to suspend
sandboxes and reclaim their memory via
snapshotting~\cite{catalyzer,reap,faasnap,spice}.
Within a turn, however, the sandbox must remain ready across
short LLM waits and tool executions. 
(iii) While CPU contention can compromise latency
guarantees, memory oversubscription terminates tasks
and discards their progress.
Thus, existing schedulers waste memory or kill
tasks: declared resources ~\cite{burns2016borg,k8sresources,borg,autopilot,reiss2012heterogeneity}  provision for a rare
worst case, and fixed per-machine sandbox limits~\cite{k8smaxpods,firecracker} are
either too conservative or too aggressive.

Existing dynamic approaches also miss how sandbox memory
demand varies over time.
Usage-based admission~\cite{borg,trimaran} considers only
current usage and may admit a sandbox whose later demand
exceeds the capacity.
Oversubscription systems~\cite{resourcecentral,autopilot,coach,takeittothelimit}
predict demand from history but miss the memory spikes of
individual tool executions.
Agent systems~\cite{continuum,astraea,specbox,paste,tao}
predict tool durations or upcoming actions, but only to
accelerate individual tasks.

Fortunately, we also observe 
opportunities for efficient and dense sandbox packing.  
First, memory demand can be estimated from prior
executions of similar tasks.
Second, sandboxes reach their peak memory demand only
briefly.
Hence, two agents can share a machine with less memory than the sum of their peak demands if they peak at different times.
Third, agents reveal their upcoming commands before
executing them, allowing a scheduler to anticipate memory
increases.
However, agents may follow different execution paths, 
e.g., requiring different
numbers of compilation and profiling steps to optimize
a program.
Thus, a scheduler must refine its predictions
during execution and handle the
prediction errors.

We present \emph{\sys}, a cluster scheduler for agent sandboxes
that exploits temporal variations in memory demand to enable
dense packing while managing CPU resources to meet latency SLOs.
For each turn, \sys predicts its duration and how its memory
and CPU demands evolve over execution.
At the core of \sys is the \emph{Memory Curve}, which describes
how a turn's memory demand evolves throughout its execution.
\sys builds on three main ideas.

First, to exploit the short and predictable memory peaks
of agent sandboxes, \sys uses Memory Curves to guide
sandbox admission and placement.
It learns these curves from prior executions of similar
tasks and refines them based on memory usage
observed in previous turns of a session. 
\sys packs turns so that
their combined predicted memory demand stays within 
machine's capacity at all times.

Second, as agents may follow different execution paths, 
\sys continuously reevaluates
its memory predictions. 
It uses hints from the upcoming command to anticipate deviations from 
predicted curves and adjusts memory reservations
before the additional memory is allocated.
If the machine cannot accommodate the increase, \sys
temporarily delays the corresponding tool execution.
To handle deviations that hints cannot anticipate, it 
monitors actual memory usage, restricts 
new admissions
to machines at risk of memory exhaustion, and, as a last
resort, restarts turns killed due to memory exhaustion
on other machines.

Third, \sys exploits long idle times between turns
to reclaim memory and short idle times within turns
to share CPUs while meeting latency SLOs.
Between turns, \sys reclaims memory occupied by idle sandboxes
by moving them to shared storage.
When a user initiates a new turn, \sys restores the sandbox
on a machine selected based on its predicted memory demand.
Within turns, 
it manages CPU contention by allocating
cores based on predicted CPU demands and prioritizing turns
with tight SLO slacks. 

We evaluate \sys with widely used agent workloads.
To isolate the benefit of Memory Curves, we also construct
a strong baseline that combines peak reservations,
suspension between turns, and SLO-aware queueing.
It still reserves the peak memory of each
active turn throughout its execution. Compared to the strongest baseline, on average across workloads,
\sys increases throughput under latency SLOs by 43\% and reduces median latency by 58\%, with no out-of-memory kills.
\sys is within 6\% of an oracle scheduler that knows the exact memory demand of every turn.
 
To the best of our knowledge, \sys is the first cluster scheduler to place persistent agent sandboxes using predictions of their memory demand over time.
In summary, we make the following contributions:
\begin{itemize}[leftmargin=*,labelindent=0pt,topsep=1pt,itemsep=0pt,parsep=0pt,partopsep=0pt]
  \item We characterize resource usage of agentic workloads and identify the temporal patterns and task-specific memory behavior that enable dense sandbox packing  (\S\ref{sec:char}).

  \item We design and implement \sys, a cluster scheduler for agentic sandboxes which places turns by predicted Memory Curves, corrects mispredictions using upcoming commands and live memory usage, reclaims idle memory, and schedules CPU to meet SLOs (\S\ref{sec:design}).
  
\item We evaluate \sys across five agent workloads against
seven baselines.
It improves throughput under latency SLOs by 43\%
over the strongest baseline 
(\S\ref{sec:eval}). 
\end{itemize}

\section{Characterizing Agent Sandboxes}
\label{sec:char}

\begin{figure*}[t]
  \centering
  \includegraphics[width=1\textwidth]{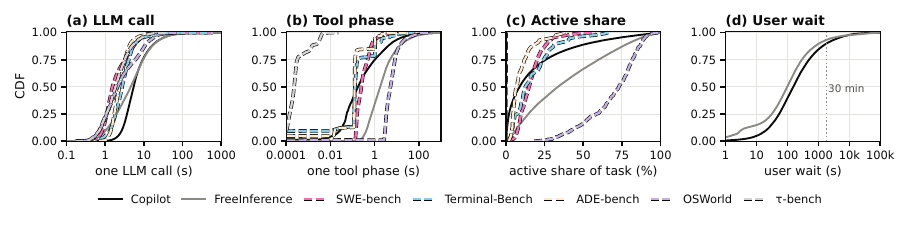}
  \caption{
  CDF of (a) time of an LLM call, (b) time of a tool phase, (c) a fraction of total task time spent on tool execution, and (d) time spent on user wait. Dashed lines show our measurements and solid lines show our analysis of open-source production traces.
  }
  \label{fig:char:idle}
\end{figure*}

\begin{figure*}[t]
  \centering
  \includegraphics[width=1\textwidth]{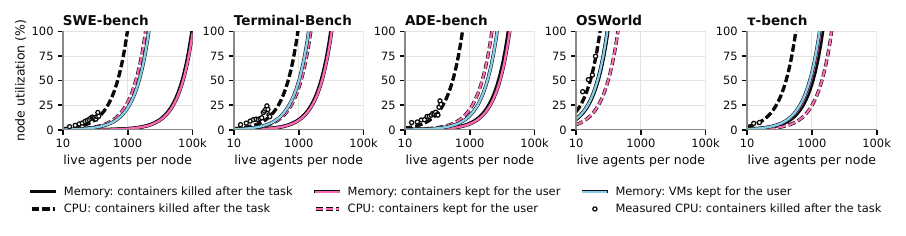}
  \caption{Resource constraints under different sandbox lifetime policies as the number of live agent sessions increases.}
  \label{fig:char:binding}
\end{figure*}

\begin{figure}[t]
  \centering
  \includegraphics[width=\columnwidth]{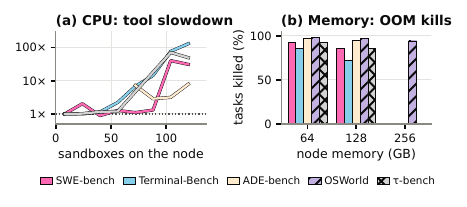}
  \caption{(a) P90 tool phase duration vs. number of sandboxes. (b) Percentage of killed tasks vs. per-node memory capacity.}
  \label{fig:char:cost}
\end{figure}

To understand how to efficiently pack agent sandboxes, we characterize their execution behavior and resource demands. We investigate three questions: (1) how agent sandboxes use resources throughout execution, (2) how resource contention and varying demands affect the efficiency and reliability of agent colocation, and (3) whether future resource demands can be anticipated and used to improve packing decisions. These findings motivate a scheduler that accounts for the dynamic resource demands of agent sandboxes to enable efficient and reliable resource sharing.

\vspace{1pt}
\noindent\textbf{Methodology.} We study five workloads: SWE-bench~\cite{swebench}, Terminal-Bench~\cite{terminalbench}, ADE-bench~\cite{adebench}, OSWorld~\cite{osworld}, and $\tau$-bench~\cite{taubench}. These workloads cover popular agentic use-cases: software engineering, terminal-based tasks, data engineering, desktop interaction, and customer-service conversations.
We collect independent agent executions using Qwen3-Coder-30B-A3B~\cite{qwen3} and replay the recorded interactions on our cluster.
Our cluster has three workers and one scheduler machines. Each worker has two Intel Xeon Gold 6142 processors (64 hardware threads), 376 GB of memory, and runs Ubuntu 22.04.
Additionally, we analyze publicly available production traces from Azure Copilot~\cite{copilottraces} and FreeInference~\cite{freeinference}.

\vspace{1pt}
\noindent \textbf{Insight \#1: Agent sandboxes spend most of their time idle.}
Agent sandboxes alternate between executing tools and waiting for the LLM to generate the next action. Fig.~\ref{fig:char:idle} shows the cumulative distributions of LLM call durations, tool execution times, active sandbox execution fractions, and waiting times between user turns.
A median sandbox spends less than 15\% of its execution time actively running tools in most workloads (Fig.~\ref{fig:char:idle}(c)).
Sandboxes spend most of the remaining time waiting for the LLM. This leaves CPUs largely underutilized. Hence, we have opportunities to (i) colocate many sandboxes on a server and (ii) terminate sandboxes while waiting for the LLM and recreate them when execution resumes.

However, sandboxes frequently resume execution. Individual tools last only 0.12--0.25 seconds at the median in most workloads,
while LLM calls last 1.54--2.73 seconds across workloads (Fig.~\ref{fig:char:idle}(a--b)).
Production workloads spend similar amount of time on LLMs: median LLM calls last 5.3 and 4.6 seconds in Azure Copilot and FreeInference, respectively.

These short waiting times make repeatedly terminating and recreating sandboxes impractical.
This would incur initialization overhead and require restoring their execution state.
Idle times between user turns are longer. Median interval between user turns in Azure Copilot is 151.6 seconds (Fig.~\ref{fig:char:idle}(d)). This provides more time to reclaim sandbox resources and recreate the environment when the user returns. Hence, a scheduler should keep sandboxes ready and
share CPUs within turns, while reclaiming
sandbox memory between turns.

\begin{figure}[t]
  \centering
  \includegraphics[width=\columnwidth]{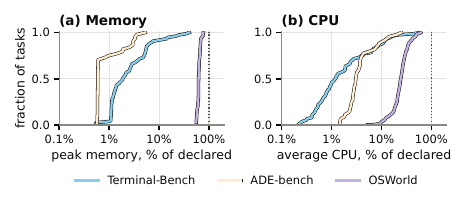}
  \caption{
  % Declared resource requirements vs. measured usage.
  CDF of peak memory and average CPU usage vs. declared requirements.}
  \label{fig:char:declared}
\end{figure}

\vspace{1pt}
\noindent \textbf{Insight \#2: Safe sandbox packing depends on resource demands and sandbox lifetime.}
Although sandboxes spend most of their time idle, packing too many on the same machine can lead to resource contention and execution failures. Fig.~\ref{fig:char:cost} shows the consequences of oversubscribing CPUs and memory. CPU contention substantially slows down tool execution.
The 90th-percentile (P90) tool execution time increases from 0.28 to 8.66 seconds (31$\times$) for SWE-bench, 129$\times$ for Terminal-Bench, and 49$\times$ for $\tau$-bench with $\sim$120 sandboxes per node, compared to 0--15 sandboxes (Fig.~\ref{fig:char:cost}(a)).
Memory exhaustion, on the other hand, terminates entire tasks. Fig.~\ref{fig:char:cost}(b) shows the fraction of tasks killed when up to 256 sandboxes share nodes with different memory capacities. With 128~GB, 72.1--97.2\% of tasks are killed due to insufficient memory across workloads, and with 256~GB, 94.3\% of OSWorld tasks are still killed.
Thus,
aggressive sandbox packing can degrade performance or fail tasks.

The resource that limits packing density depends on
sandbox lifetime.
Fig.~\ref{fig:char:binding} shows that when
sandboxes are terminated after each task, CPU reaches
capacity before memory on all workloads.
However, sandboxes that persist between turns retain
memory even while inactive, making memory the limiting
resource in some workloads.
This effect is particularly pronounced for VMs, which
retain memory allocated in earlier execution phases.
Hence, placement must prevent memory exhaustion,
while CPU scheduling must protect latency.

\vspace{1pt}
\noindent \textbf{Insight \#3: Static memory reservations leave packing capacity unused.}
Declared resource requirements substantially exceed
actual usage.
Fig.~\ref{fig:char:declared} shows, for each task,
its peak memory and average CPU usage as a share of its
declared asks, for the three workloads that
declare them (others declare none).
At the median, ADE-bench and Terminal-Bench tasks reach
only 0.59\% and 1.89\% of their declared memory,
respectively, and OSWorld tasks use 62.0\% of the memory
declared for their VM.
CPU usage is similarly far below the declared:
1.21\%, 3.08\%, and 24.5\% at the median for
Terminal-Bench, ADE-bench, and OSWorld.
Thus, declared resource reservations leave much of a
machine's capacity unused.

\begin{figure}[t]
  \centering
  \includegraphics[width=\columnwidth]{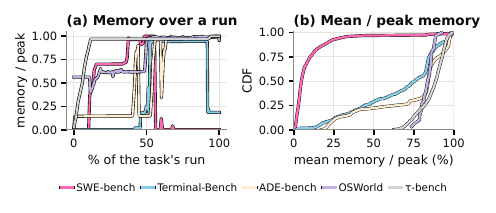}
  \caption{(a) Memory over one task's run relative to its peak. (b) CDF of each task's mean memory relative to its peak.}
  \label{fig:char:curves}
\end{figure}

A task's memory demand varies throughout its execution.
Fig.~\ref{fig:char:curves} shows that memory peaks
are often short and occur well after a task begins.
Hence, reserving peak memory throughout a task's
execution leaves capacity unused during periods of
lower usage.
Moreover, different sandboxes reach their memory peaks
at different times.
Thus, accounting for temporal variations in memory
demand can allow more sandboxes to share a machine
without exceeding its memory capacity.
CPU demand is similarly bursty: the busiest 10\% of a
task's time accounts for 75.7--84.8\% of its CPU usage
at the median.

\begin{figure}[t]
  \centering
  \includegraphics[width=1\columnwidth]{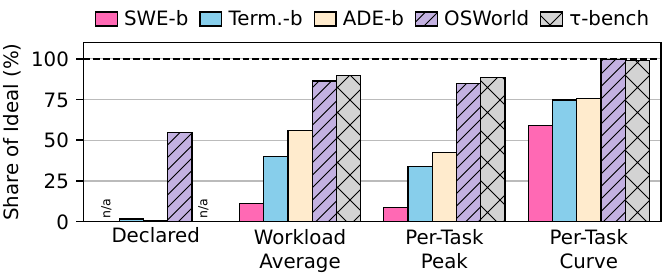}
  \caption{Normalized number of sandboxes that fit on one node under different memory reservation policies.}
  \label{fig:char:room}
\end{figure}

\begin{figure*}[t]
  \centering
  \includegraphics[width=1\textwidth]{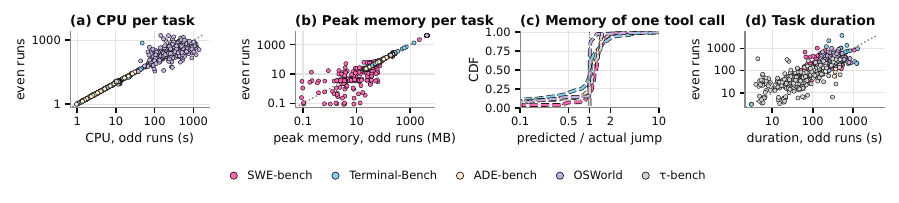}
  \vspace{-9mm}
  \caption{(a) CPU time and (b) peak memory per task in odd vs.\ even replays of the same recorded execution. (c) CDF of predicted vs.\ actual size of large memory jumps caused by individual tool calls. (d) Task duration in odd vs.\ even runs among four independent executions of each task.}
  \label{fig:char:predict}
  \vspace{-4mm}
\end{figure*}

Overall,
Fig.~\ref{fig:char:room} compares the number of sandboxes
that fit on a machine under four memory reservation
strategies: declared requirements, average memory demand
across tasks of a workload, each task's peak memory
demand, and each task's time-varying memory curve.
We normalize these results to an ideal that reserves
only the memory each sandbox uses at each moment.
Per-task peaks reach only 42\% and 34\% of the ideal
for ADE-bench and Terminal-Bench, while per-task
curves increase this to 75\% for both.
For SWE-bench, whose memory spikes occur during
individual commands, curves increase this from
8.6\% to 58.9\%.
For OSWorld and $\tau$-bench, whose memory demand
varies less over a task, peaks already reach
85.0--88.5\% of the ideal and curves reach
98.8--99.8\%.
Hence, a single memory estimate per sandbox cannot
capture its varying memory demand
and
% Hence,
placement should account for how each turn's
memory demand evolves over its execution.

\vspace{1pt}
\noindent \textbf{Insight \#4: Task history and next commands make resource demand partly predictable.}
We investigate whether prior task executions can
predict how memory demand evolves over a turn.
We first replay tasks several times and compare odd and even replays. As shown in Fig.~\ref{fig:char:predict}(a--b), CPU time and peak memory lie close to the diagonal. The Spearman correlation of peak memory across replays is 0.854--0.964 across workloads. Thus, resource demand is determined by the commands a task runs, not by run-to-run noise.

However, the agent does not run the same commands every time. We record four independent executions of each task with the live LLM. Fig.~\ref{fig:char:predict}(d) shows that their durations differ widely.
Only 29.4--52.6\% of the variance in duration comes from differences between tasks.
The rest comes from executions of the same task taking different paths.
Memory differs as well. Suppose a scheduler reserves memory for a SWE-bench task based on the memory curve of one past execution of that task.
We measure that in 97\% of cases, the new execution exceeds this reservation at some point during its run. This happens because each execution follows only one of the many paths the agent can take.
Thus, a scheduler should combine many past executions with similar demands and reserve for the upper end of their range, so that a new execution still fits even if it takes a different path.

History cannot tell which path the current execution will take. However, the agent reveals each step before running it:
LLM's response contains the next command, which the sandbox executes only afterwards. If this command indicates how much memory the step will need, a scheduler could reserve memory  before a spike, instead of reserving it for the whole run. Hence, we check if the next command reveals large upcoming memory increases.
For each such tool call, we predict the increase from the same command type
in other executions. Fig.~\ref{fig:char:predict}(c) shows the predicted increase relative to the actual one. The prediction covers the full increase for 49.7--85.4\% of these tool calls, and at least half of it for 80.1--100\%. Thus, the next command warns of a memory spike before it happens.

Hence, a scheduler can use task history to predict
memory demand for placement and command hints to
refine these predictions during execution.
As neither source provides exact predictions,
the scheduler must also correct prediction errors.

\begin{table}[t]
  \centering
  \footnotesize
  \setlength{\tabcolsep}{5pt}
  \begin{tabular}{@{}lrr@{}}
    \toprule
    Mechanism & Containers & VMs \\
    \midrule
    Resize; Pause                & 0.01\,s; 0.05\,s          & 0.01\,s;  0.05\,s \\
    % Pause                 & 0.05\,s           & 0.05\,s \\
    Swap out; Re-route             & 0.1\,s; 2.2--12.0\,s            & 2.1\,s; 32.0\,s\\
    % Re-route              & 2.2--12.0\,s      & 32.0\,s \\
    Live migration        & 3.3--3.5\,s & 3.4\,s \\
    Restart: remove       & 0.2--0.4\,s       & 0.5\,s \\
    Restart: recreate     & 11.2--25.2\,s     & 191.2\,s \\
    \bottomrule
  \end{tabular}
  \caption{Median overheads of safeguard mechanisms.}
  \label{tab:char:mechanisms}
\end{table}

\vspace{1pt}
\noindent \textbf{Insight \#5: Safeguards differ in cost by four
orders of magnitude.}
As neither task history nor upcoming commands predict
memory demand exactly, a scheduler needs safeguards to
handle mispredictions.
There are several possible mechanisms that differ in
their execution overheads, ability to reclaim memory,
and impact on sandbox execution state.
Table~\ref{tab:char:mechanisms} compares the overheads of
seven such mechanisms.

Resizing changes a running sandbox's memory limit in
0.01 seconds, provided sufficient memory is available
when raising the limit.
Pausing freezes the sandbox's processes in 0.05 seconds
but does not release its memory.
Swapping out moves the sandbox's memory to disk,
taking 0.1--2.1 seconds depending on its size.
Moving this memory to storage shared by all machines
takes a similar time: over a 25~Gb/s network, transferring a 4.1~GB VM snapshot
to or from shared storage takes less than 2 seconds.
Re-routing transfers the sandbox's files to another machine
but loses its running
processes{\color{black}, and most of this time is spent saving the
files, while the transfer itself takes only 0.4--2.3 seconds}.
Live migration preserves both memory and running
processes when moving a sandbox to another machine.
Restarting removes the sandbox and recreates it by
replaying its commands from the beginning.

Hence, to pack sandboxes efficiently and reliably, a scheduler should handle most mispredictions with fast mechanisms, such as raising a sandbox's limit before the sandbox needs more memory, and should restart a sandbox only when it would otherwise fail, since restarting costs the most.

\section{Design of \sys}
\label{sec:design}
\label{sec:design:overview}
Based on the insights from Section~\ref{sec:char},
we design \sys, a cluster scheduler that exploits temporal
variations in resource demand to densely pack agent sandboxes.
As sandboxes are idle most of the time and reach their
peak memory demand only briefly (Insights~\#1 and~\#3),
\sys predicts resource demands over time, places turns
based on these predictions, and adapts to mispredictions
during execution.

Memory is the dominant resource for placement, as it is
the first one to fill up a node and memory exhaustion
causes OOM kills (Insight~\#2).
CPU contention, in contrast, primarily affects tool
execution latency.
Hence, \sys uses memory predictions to determine which
turns can safely share a node and manages CPU resources
to meet their latency SLOs.

\begin{figure}[t]
  \centering
  \includegraphics[width=\columnwidth]
  {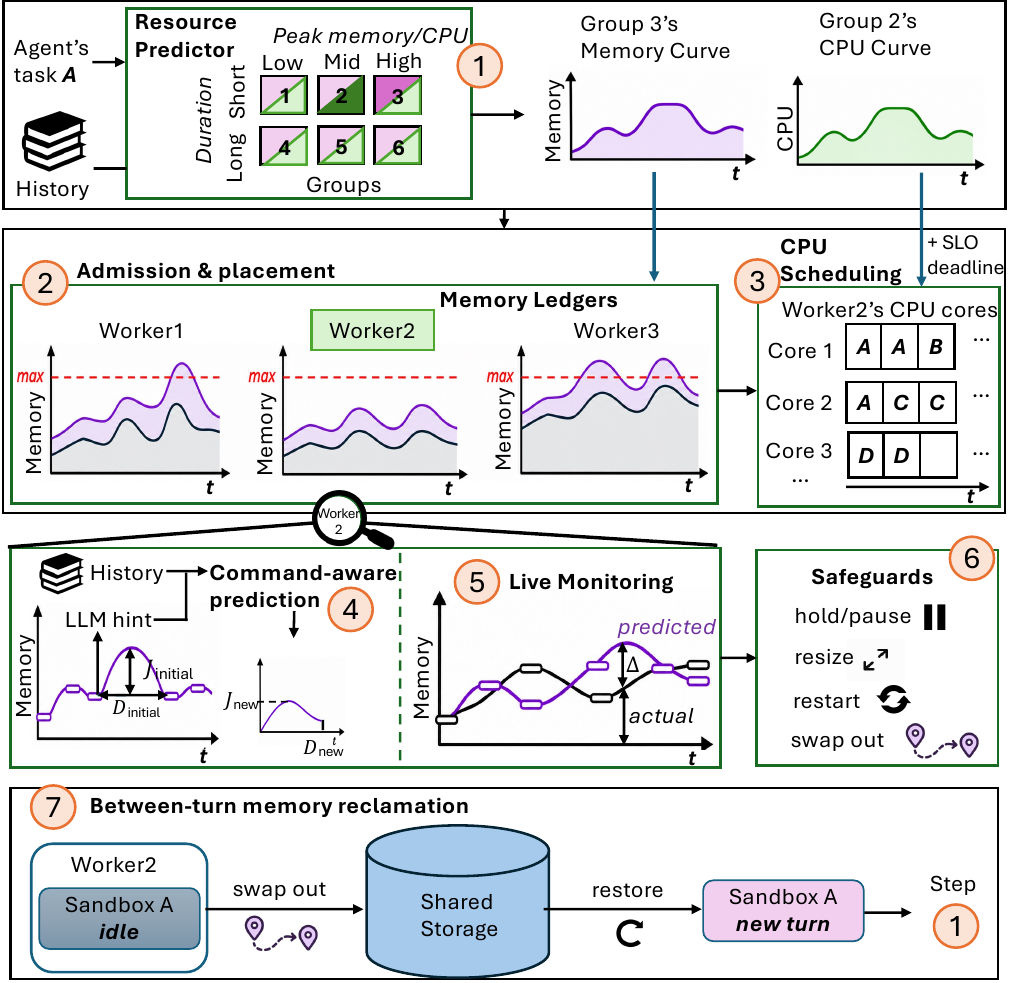}
  \vspace{-5mm}
  \caption{Overview of \sys.}
  \label{fig:design:overview}
  \vspace{-3mm}
\end{figure}

Fig.~\ref{fig:design:overview} shows the organization of \sys.
A central scheduler places turns on workers, while a
worker manager on each node manages local sandboxes
and reports their resource usage to the scheduler.
\circled{1} When a turn arrives, \sys predicts its duration
and how its memory and CPU demands evolve over execution.
As agents may follow different execution paths 
% even for the same task 
(Insight~\#4), \sys groups historical
executions with similar duration and peak memory and builds
a representative curve for each group.
It further refines its predictions using the execution
history of the current session.

\circled{2} Using the predicted Memory Curve, \sys determines
when and where the turn can execute.
For each worker, \sys maintains a Memory Ledger that tracks
the aggregate predicted memory demand of running turns over time.
A turn is admitted if adding its Memory Curve to
a worker's ledger keeps the combined demand within the
worker's admission limit over its execution.
Otherwise, the turn remains in the scheduling queue.
\circled{3} Once a turn is admitted, \sys manages CPUs based on predicted CPU demands and prioritizes
turns 
with tightest SLO slacks. 

Since predictions are only partly accurate (Insight~\#4),
\sys reevaluates memory reservations during execution
using two sources of information.
\circled{4} It uses upcoming tool commands to anticipate
memory increases before they occur.
\circled{5} It monitors actual memory usage to detect
deviations from the predicted Memory Curves.

\circled{6} When either source indicates that a turn needs
more memory than reserved, \sys invokes safeguards.
It increases memory reservations, temporarily delays
commands if the worker cannot accommodate the increase,
and restricts admissions to workers whose memory demand
grows faster than predicted.
If an OOM kill occurs despite these safeguards,
\sys restarts the affected turn on another worker.

\circled{7} Finally, \sys exploits long idle periods
between turns to reclaim sandbox memory (Insight~\#1).
After a short idle timeout, \sys moves sandbox
% 's state 
to shared storage and releases its memory reservation
once the transfer completes.
% When the next turn arrives
For next turn, \sys applies the same
admission policy to select a new worker and restores
the 
sandbox there.

The rest of this section describes each part of \sys{}: the Memory Curves and the predictors that build them
(\S\ref{sec:design:prediction}), the admission policies (\S\ref{sec:design:admission}), the hints and safeguards
(\S\ref{sec:design:adaptation}), and SLO-aware scheduling of turns and cores (\S\ref{sec:design:slo}).

\subsection{Resource Curve Prediction}
\label{sec:design:prediction}

To pack sandboxes according to their changing resource
demands, \sys predicts how much memory and CPU a turn
will consume over time. We represent these predictions
as \emph{Resource Curves}, which estimate resource usage
over short time intervals (e.g., 2\,s). The Memory Curve
drives admission and placement
(\S\ref{sec:design:admission}), while the CPU Curve
guides core allocation (\S\ref{sec:design:slo}).
\sys also predicts turn duration to determine how
long resources must be reserved and to establish SLO
deadlines. These predictions are initially derived
from historical executions and refined as new
information becomes available during execution.

\vspace{1pt}
\noindent \textbf{Historical resource profiles.}
As agents can follow different execution paths (Insight \#4),
predicting the exact resource demand of a turn is
difficult.
Hence, \sys groups executions of tasks with similar
resource demands and builds a representative profile
for each group.
This simplifies prediction to identifying a turn's
group and makes resource profiles less sensitive to
variations in individual execution paths.

To form these groups, \sys classifies completed
training turns by their duration and peak process
memory. Duration is divided into short and long
turns at the median, while peak memory is divided
into low, medium, and high ranges at the 50th and
90th percentiles. Combining these classifications
produces six groups, each representing executions
with similar duration and peak memory requirements.

For each group, \sys constructs a Memory Curve by
dividing execution time into short intervals and
computing the 95th percentile of process memory
consumption across the group's turns in each interval.
When a turn finishes earlier than others in its group,
its last observed memory consumption is carried
forward. \sys also computes a peak reservation as
the 95th percentile of maximum process memory
consumption across the group. CPU Curves are
constructed using the same procedure, with CPU
consumption in place of memory. The curves capture
how resource demand evolves during execution,
while the peak reservation provides a conservative
estimate of overall memory requirements.

The Memory Curves account for memory consumed by
processes running inside the sandbox. Since each
sandbox also requires memory for the VM itself,
\sys adds this overhead to the predicted process
memory when determining the total memory reservation.

\vspace{1pt}
\noindent\textbf{Predicting incoming turns.}
\sys selects a resource profile based on the
execution history available for the session.
For the first turn, it uses the group most
frequently associated with the task in historical
executions, breaking ties in favor of the
higher memory demand group. As session
has not yet established its execution behavior,
\sys uses the group's peak reservation as a
constant memory estimate. Hence, it places the first turn of a session using
a constant memory reservation, and curve-based
placement 
from then on.

In next turns, \sys uses the behavior
of the preceding turn to refine predictions.
When a turn finishes, system classifies it into
one of the six groups based on its observed
duration and peak memory. The next turn uses Resource Curves of that same group,
due to the similarity in consecutive
turns while accounting for differences in their
execution paths.

For tasks without execution history, \sys first
uses profiles from tasks sharing the same
repository and sandbox image. If no such
profiles exist, it uses the largest
peak reservation among the workload's groups.
Once the first turn completes, next 
predictions use the session's measurements. 

\sys also predicts turn duration for memory
admission and SLO scheduling. For admission,
underestimating duration can cause the Memory
Ledger to release a turn's reservation while
it is still running, 
leading to
memory overcommitment. Thus, \sys uses
the P95 of historical durations
to determine how long memory is reserved.
For SLO scheduling, \sys uses the median
duration to estimate typical completion time
and establish deadlines (\S\ref{sec:design:slo}).

If a turn exceeds its predicted duration,
\sys extends its memory reservation using
the group's peak reservation. To estimate
how much longer the turn may run, \sys
considers only historical executions that
have lasted at least as long, excluding
non-representative shorter executions.

\subsection{Memory-Aware Admission Policies}
\label{sec:design:admission}

{\color{black} \sys uses Memory Curves to determine which turns
can execute together and where to place them.
As memory varies over execution,
reserving each turn's peak memory for its entire
duration would leave  capacity unused. 
\sys accounts for when each turn is expected
to consume memory, allowing turns with peaks at
different times to 
share a node.

\vspace{1pt}
\noindent\textbf{Admission and placement.}
For each node, \sys maintains a \emph{Memory Ledger} that
tracks the aggregate predicted memory consumption
of its running turns over time.
The ledger covers a fixed future horizon
(e.g., 12 hours), divided into the same intervals
as the Memory Curves. 
When a turn arrives, \sys evaluates if its
predicted memory demand can be accommodated with 
the turns already running on each node.
Let $L_n(t)$ denote the memory reserved in node $n$'s
ledger at future time $t$, and let $c(t)$ denote the
incoming turn's Memory Curve, aligned with its
proposed start time.
A node is eligible only if
\[
    L_n(t) + c(t) \leq \Lambda, \quad \forall t,
\]
where $\Lambda$ is the node's memory admission limit.

Checking the entire predicted execution ensures that
the combined predicted memory demand does not exceed
the node's admission limit at any future interval.
At the same time, the scheduler can exploit differences
in when turns reach their peak memory consumption.

Among eligible nodes, \sys selects the one with the
lowest predicted peak aggregate memory after adding
the incoming turn.
This avoids concentrating memory-intensive periods
on the same node and preserves capacity for future
admissions.
On tie, scheduler selects the node with
the fewest running turns.
When a turn starts, its Memory Curve is added to the
selected node's ledger, aligned with its start time.

\vspace{1pt}
\noindent\textbf{Accounting for prediction errors.}
To accommodate prediction errors and unexpected memory
increases, \sys reserves a fraction $h$ of each node's
physical memory as headroom.
For a node with capacity $B$, the admission limit is
$\Lambda = (1-h)B$. 
\sys also accounts for deviations between predicted
and actual memory consumption when evaluating admission.
It compares each node's measured memory usage 
with its current ledger estimate.
If measured usage exceeds the estimate,
\sys adds the difference to the node's predicted memory
demand in every future interval when evaluating placement.
Additional safeguards for handling prediction errors
during execution are described in
\S\ref{sec:design:adaptation}.

\vspace{1pt}
\noindent\textbf{Deferred admission.}
Turns that cannot be admitted immediately remain in
a central queue.
\sys enforces a per-node limit on concurrent sandboxes
and considers queued turns in SLO-aware priority order.
To avoid leaving capacity idle while waiting for a
particular turn to fit, the scheduler permits
backfilling by other eligible turns.
We describe queue ordering, backfilling, and CPU
allocation in \S\ref{sec:design:slo}.

\vspace{1pt}
\noindent\textbf{Managing sandboxes between turns.}
A turn's memory reservation remains in the ledger
until the turn completes.
If a turn runs longer than predicted, \sys extends
its reservation using the group's peak memory estimate,
as described in \S\ref{sec:design:prediction}.
This prevents the scheduler from admitting new turns
based on memory that is still occupied by an existing
sandbox.

Although an agent's sandbox must preserve its execution
state across turns, it does not need to remain in a
worker's memory while waiting for the next user request.
These waiting periods can be substantially longer than
tool execution (\S\ref{sec:char}, Insight~\#1).
On the other hand, moving a sandbox's memory to shared storage takes less
than 2 seconds (Insight~\#5), which is far less than the minutes
between turns.

When a turn completes, \sys replaces its Memory Curve
in the ledger with the sandbox's measured memory usage
at completion.
It keeps the sandbox on the worker for a short time (e.g., 5\,s),
to allow immediate follow-up turns to resume in place.
After the timeout, \sys moves the sandbox's state to
shared storage and releases its reservation once the
transfer completes.

When platform receives the next user query,
\sys uses the turn's predicted Memory Curve and the
same admission policy as for a new turn to select a node.
While the LLM processes the query, \sys begins restoring
the sandbox from shared storage on the selected node.
The first tool call waits only if restoration is still
in progress.
This allows returning sessions to use available capacity
anywhere in the cluster without losing their execution
state.}

\subsection{Command Hints and Safeguards}
\label{sec:design:adaptation}
{\color{black}
Memory Curves allow \sys to pack sandboxes based on
their predicted demands, but these
predictions are not always accurate. 
Underestimating memory demand can cause the
scheduler to admit more turns than a node can
accommodate, 
leading to OOM kills.
To reduce this risk, \sys uses upcoming tool commands
to refine its memory predictions and employs safeguards
to handle mispredictions.

\vspace{1pt}
\noindent\textbf{Command-aware prediction.}
While Memory Curves capture typical memory consumption
of a turn, upcoming tool commands, hinted by LLM, provide more
specific information about its short-term demands.
\sys uses this information to refine memory estimates
before commands execute. 
From historical executions, it builds a
lookup table of command-level memory increases
and durations. Each entry records P95 of both quantities, indexed by
project, command type, and whether the command
is executed for the first time in the session.
This captures operations whose
initial execution is more expensive, such as
package installation, which may download and
build dependencies that subsequent executions
reuse. 
Before executing a command, the worker manager
reports the command and the sandbox's current process
memory consumption.
The predictor retrieves the expected memory increase
and duration from the most specific matching entry.
If no such entry exists, it progressively falls back to
broader command categories and finally to
workload-level statistics.

\vspace{1pt}
\noindent\textbf{Command-aware reservation updates.}
\sys uses these predictions to adjust memory
reservations before commands execute.
Let $a$ denote the current process memory, $J$
the predicted memory increase, and $D$ the
predicted command duration. If $a+J$ exceeds
the turn's current reservation by more than
a fraction $\theta$ (e.g., 10\%), \sys raises the
reservation to the larger of its existing value
and $a+J$ for the next $D+2$ seconds.
This is immediately reflected in the
turn's Memory Curve and the node's Memory Ledger,
ensuring that subsequent admissions account for
the anticipated memory increase. Limiting the
adjustment to the predicted command duration
with a small safety margin avoids reserving
additional memory indefinitely for a short-lived
increase.

\vspace{1pt}
\noindent\textbf{Command holding.}
While updating the reservation prevents next
admissions from overlooking the anticipated memory
increase, it does not ensure that the turns already
running on the node leave sufficient memory for
the upcoming command.
Thus, before executing the command, \sys checks
if node's measured memory consumption plus
$J$ would exceed its physical capacity $B$.
If so, and other turns are running on the node,
\sys temporarily holds the command and rechecks
memory availability every few seconds.
This gives other commands time to finish and release
memory before the anticipated increase occurs.
To limit the impact on turn latency, \sys bounds
the holding time based on the historical duration
of large memory spikes.
The command proceeds when sufficient memory
becomes available.
If the time limit expires, \sys allows the command
to proceed even if insufficient memory is available
to accommodate its predicted demand.
Hence, command holding reduces the risk of OOM
kills but cannot eliminate them.

\vspace{1pt}
\noindent\textbf{OOM recovery.}
A command may consume more memory than predicted
or proceed after its hold expires while insufficient
memory is available.
As restarting is 
expensive (Insight \#5), \sys restarts a turn only
after an actual OOM kill.
To lose as little work as possible, \sys sets
the OOM priority of each sandbox by the start
time of its turn, so that the kernel favors killing
the most recently started turn.
If the kernel kills a process in a sandbox,
\sys stops the affected sandbox and releases
its reservation in the Memory Ledger.
As the interrupted turn has already lost
execution time, \sys places it at the front
of the admission queue.
It restarts the turn once a different node
satisfies the admission checks.
\sys pauses new admissions to the
affected node for a threshold 
(e.g., 10\,s) to let memory usage stabilize.
To limit work spent on repeated failures,
\sys permits at most three restarts per turn.}

\subsection{SLO-Aware Scheduling}
\label{sec:design:slo}

While memory determines how many sandboxes can safely
share a node, CPU contention 
affects their
execution latency (\S\ref{sec:char}, Insight~\#2).
To meet latency SLOs, \sys makes two scheduling
decisions: which waiting turn to admit next and how
to allocate CPUs among turns running
on a node.
The former determines how long turns wait for
admission; the latter determines how quickly
they progress once admitted.

\vspace{1pt}
\noindent\textbf{Queue priority.}
For a turn arriving at time $t_a$ with predicted
duration $\hat{D}$, \sys sets its deadline to
$t_a + k\hat{D}$, where $k$ is the SLO factor.
A \emph{feasible} turn 
can finish
in this deadline based on predicted duration.
The admission queue prioritizes restarted turns,
which have already lost execution progress, followed
by feasible turns in earliest-deadline-first order.
Turns that can no longer meet their deadlines are
scheduled by arrival time, preventing them from
delaying turns whose SLOs remain achievable.
When the highest-priority turn cannot fit on any node,
\sys reserves its Memory Curve at the earliest feasible
start time across workers.
Other queued turns may bypass it only if their Memory
Curves fit without delaying its reserved start time.
\sys updates this reservation as the Memory Ledgers change.

\vspace{1pt}
\noindent\textbf{CPU allocation.}
As \sys places turns based on their memory demand,
a node can host more sandboxes than it has cores.
This is feasible since sandboxes execute tools
only briefly (Insight~\#1), but CPU contention 
arises when multiple sandboxes execute tools
simultaneously.
A turn slowed by CPU contention not only risks
missing its SLO but also holds its memory reservation
longer, delaying the admission of
subsequent turns.
Thus, \sys prioritizes CPU allocation to turns
at risk of missing their deadlines.
It groups the threads of each sandbox into a few
scheduling units, each of which runs on at most one
core at a time, and sets the number of units from
the peak of the turn's predicted CPU Curve.
On tool execution, the sandbox uses all of its
units, and \sys removes units while the sandbox
waits for the LLM.

\section{Implementation}
\label{sec:implem}
We implement \sys as a standalone scheduler in $\sim$5K lines of Python: 2,1K for scheduler,
1,9K for worker manager, and 1K for building the Resource Curves and  command table offline.
The scheduler and workers communicate via HTTP.
Containers run on Docker~\cite{docker}, and VMs run on Cloud Hypervisor~\cite{cloudhypervisor}.
We also port \sys to Kubernetes~\cite{burns2016borg}, where the scheduler runs as a custom Kubernetes scheduler~\cite{k8sscheduler} that binds each sandbox
pod to the worker it selects (\S\ref{sec:design:admission}), and the
worker manager runs on every worker as a DaemonSet~\cite{k8sdaemonset}.

The scheduler maintains Resource Curves, command table, Memory Ledgers, and admission queue.
It builds the curves and the command table offline and refreshes them periodically, off the critical path.
We use curve and ledger intervals of 2\,s, a ledger horizon of 12\,h, and a hint threshold $\theta$ of 10\%.

The worker manager serves the command execution interface of  sandboxes on its worker, so it sees every tool
command before the command runs.
It reports each command and the sandbox's memory to the scheduler, which updates the turn's reservation
and replies in a single round trip.
Hence, a command hint changes the reservation before the command starts, and the manager holds the command
locally, rechecking every 2 \,s, when the worker's measured memory cannot accommodate the predicted increase. The holding time is capped at the P90 duration of
the largest 5\% of historical memory increases.
The manager runs all sandboxes of its worker under one parent cgroup~\cite{cgroups} whose memory limit is the worker's capacity,
and it reports the process memory of each sandbox every second, which feeds the live memory check.
It also sets the OOM score of each sandbox by the start time of its turn, so that the kernel kills the most
recently started turn first and the least work is lost.
It reports every OOM kill to the scheduler, which requeues the turn, pauses admissions to the worker for
10 \,s, and restarts a turn at most three times.

The manager schedules CPUs and moves idle sandboxes.
For a container, it maps the scheduling units to a CPU quota on the sandbox's cgroup,
and the slack of the turn to the cgroup's CPU weight.
For a VM, the units limit the host cores that its virtual CPU threads can use.
After an idle timeout of 5\,s, the manager checkpoints the sandbox to an NFS share, with CRIU~\cite{criu} for a container
and with a Cloud Hypervisor~\cite{cloudhypervisorsnapshot} snapshot for a VM, and it frees the sandbox's memory once the transfer completes.
When the 
% agent
platform receives 
% the 
next user query, the scheduler selects a worker, whose manager restores the
sandbox while the LLM processes the query.

\sys adds little latency to the critical path of a turn.
Admitting a turn takes 0.05~ms with 3 workers and 0.8~ms with 100 workers, and a command hint adds 0.02~ms of
scheduler work and one round trip of about 0.5~ms between the worker and the scheduler.
Both are negligible compared to the LLM calls of 1.5--2.7 \,s between commands (\S\ref{sec:char}).

\section{Evaluation}
\label{sec:eval}
\begin{figure*}[t]
  \centering
  \IfFileExists{figures/eval2_main.pdf}{\includegraphics[width=1\textwidth]{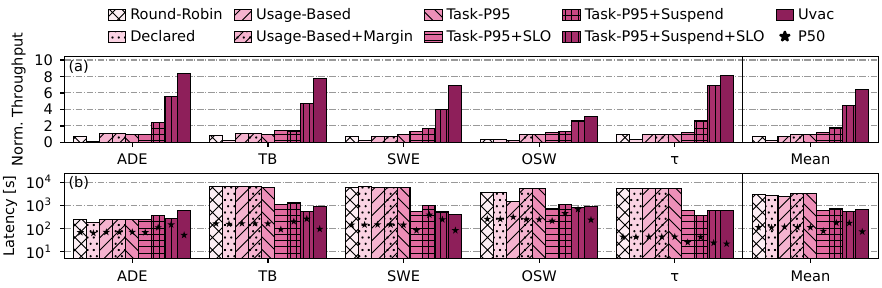}}{\fbox{\parbox[c][1.2in][c]{0.95\textwidth}{\centering TODO: figures/eval2_main.pdf}}}
  \caption{(a) Throughput under the 5$\times$ SLO, normalized to \emph{Task-P95}, and (b) P99 latency (bars)
  and P50 latency (markers) at the arrival rate of maximum throughput, on a logarithmic scale.
  Mean is the geometric mean across workloads.}
  \label{fig:eval:main}
\end{figure*}

We evaluate whether \emph{\sys{}} improves throughput under latency SLOs without OOMs
(\S\ref{sec:eval:main}), how much each technique contributes and at what cost (\S\ref{sec:eval:ablation}),
how close \emph{\sys{}} comes to an oracle and when its benefits diminish (\S\ref{sec:eval:sens}),
and if benefits persist as cluster grows (\S\ref{sec:eval:scale}).

\label{sec:eval:method}
\vspace{1pt}
\noindent\textbf{Testbed.} We use the cluster of \S\ref{sec:char}, with one scheduler machine and three workers.
Each worker has two Intel Xeon Gold 6142 processors (64 hardware threads) and 376~GB of memory, and runs
Ubuntu 22.04. A 25~Gb/s network connects the machines to each other and to the shared sandbox storage.
Unless stated otherwise, a cgroup limits the sandbox memory of each worker to 64~GB.
As many concurrent sandboxes strain the container runtime (\S\ref{sec:char}), every system keeps at most
512 sandboxes on a worker, excluding those in the shared storage.
We also use ten workers of the same type, and an event-driven simulator for 20--100 workers.
The simulator replays measured memory use and duration of every turn, and its 
accuracy 
is within 12\% of our real cluster runs. 

\vspace{1pt}
\noindent\textbf{Workloads.} We use SWE-bench~\cite{swebench}, Terminal-Bench~\cite{terminalbench},
ADE-bench~\cite{adebench}, OSWorld~\cite{osworld}, and $\tau$-bench~\cite{taubench} (\S\ref{sec:char}).
OSWorld runs in VMs and others in containers.
We record several executions of each task with Qwen3-Coder-30B-A3B~\cite{qwen3}.
A replayed turn executes every recorded tool command in its sandbox and waits for the recorded LLM response
time between commands, so it performs its real work on the cluster.
\emph{\sys{}} builds its Resource Curves and command table from  other recordings of the task, and the
history-based baselines use the same recordings. Thus, no system has seen the execution that it schedules.
A session issues a sequence of turns on one task in one sandbox, and the user sends the next turn
180 to 300 seconds after the previous one completes.
Each run is 2 hours: 
sessions arrive following a Poisson process
and we sweep the arrival rate from
light load to overload.

\vspace{1pt}
\noindent\textbf{SLOs and metrics.} A turn meets its SLO if it is not OOM-killed and its latency, from arrival
to completion, is within $k$ times its quiet time, which is its latency on an otherwise idle cluster.
We use $k=5$ by default~\cite{slo}, and also $k=2$ and $k=10$.
Our main metric is throughput under the SLO, the number of turns per minute that meet their SLO.
For each system, we report its maximum throughput across arrival rates, with the latency and OOM kills at
that rate, and we summarize workloads with the geometric mean.

\vspace{1pt}
\noindent\textbf{Baselines.} All baselines keep a session's sandbox between turns, and all except
\emph{Round-Robin} place a turn on the least loaded worker that can host it.
(1) \emph{Round-Robin} hosts a fixed number of sandboxes per worker (128, and 16 OSWorld VMs) without
checking memory.
(2) \emph{Declared} reserves the memory that the task declares, as Kubernetes resource requests
do~\cite{k8sresources}.
(3) \emph{Usage-Based} admits turns while the measured memory use stays below the capacity~\cite{borg}, and
\emph{Usage-Based+Margin} adds the best safety margin per workload, from 0\% to 30\% of the memory.
(4) \emph{Task-P95} reserves the 95th percentile of the peak memory of the task's prior
executions~\cite{autopilot}.
(5) \emph{Task-P95+SLO} also serves queued turns by their slack~\cite{shinjuku,orion}, with the best deadlines
at each SLO.
(6) \emph{Task-P95+Suspend} also suspends idle sandboxes to the shared storage, as E2B and Modal
do~\cite{e2bpersistence,modalsnapshot}, with the same storage and idle timeout as \emph{\sys{}}.
(7) We construct \emph{Task-P95+Suspend+SLO}, which combines (5) and (6).
Finally, \emph{\sys{}-Oracle} runs \emph{\sys{}} with the exact memory demand of every turn.

\subsection{Performance and Execution Reliability}
\label{sec:eval:main}
\noindent\textbf{Throughput under SLOs.}
Fig.~\ref{fig:eval:main}(a) shows the throughput under the 5$\times$ SLO.
\emph{\sys{}} attains the highest throughput in all workloads, 43\% higher on average than the strongest
baseline, \emph{Task-P95+Suspend+SLO}.
\emph{Task-P95+Suspend} frees the memory of idle sandboxes, but it serves turns in arrival order, so its
queue grows under overload and more turns miss their deadlines.
\emph{Task-P95+Suspend+SLO} serves turns by their slack, but it still reserves the peak memory of each turn
throughout its execution.
In contrast, \emph{\sys{}} reserves memory by the Memory Curve of each turn.
Hence, its gain is largest in SWE-bench, Terminal-Bench, and ADE-bench (72\%, 67\%, and 50\%), where memory
varies the most over a task (Insight~\#3), and smaller in OSWorld and $\tau$-bench (19\% and 17\%), where
peak reservations already attain 85.0--88.5\% of the ideal packing.
Among the other baselines, \emph{Declared} reserves far more memory than sandboxes use,
\emph{Round-Robin} and \emph{Usage-Based} overload workers when sandboxes grow, and
\emph{Usage-Based+Margin}, \emph{Task-P95}, and \emph{Task-P95+SLO} retain the memory of idle sandboxes.
Overall, \emph{\sys{}} improves throughput by 9.9$\times$, 30.4$\times$, 9.1$\times$, 6.6$\times$,
6.5$\times$, 5.4$\times$, and 3.6$\times$ over \emph{Round-Robin}, \emph{Declared}, \emph{Usage-Based},
\emph{Usage-Based+Margin}, \emph{Task-P95}, \emph{Task-P95+SLO}, and \emph{Task-P95+Suspend}, respectively.

\vspace{1pt}
\noindent\textbf{Latency.}
Fig.~\ref{fig:eval:main}(b) shows the latency at the arrival rate of maximum throughput.
\emph{\sys{}} reduces the P50 latency of \emph{Task-P95+Suspend+SLO} by 58\% on average.
Its P99 latency is 23\% lower in SWE-bench and within 1\% in OSWorld and $\tau$-bench.
It is higher in ADE-bench and Terminal-Bench, where \emph{\sys{}} completes 50\% and 67\% more turns within
the SLO, so more turns queue before they run.

\vspace{1pt}
\noindent\textbf{Execution reliability.}
\emph{\sys{}} incurs no OOM kills in any workload.
\emph{Task-P95} and its extensions also avoid them by reserving the peak memory of every turn, at much lower
throughput.
Baselines that ignore future memory demand kill many turns: \emph{Round-Robin} and \emph{Usage-Based} kill
68.7\% and 93.3\% of the OSWorld turns, and \emph{Usage-Based} kills 3.4\% of the $\tau$-bench turns.
\emph{Usage-Based+Margin} avoids these kills, but its margin lowers its throughput.

\begin{figure}[t]
  \centering
  \IfFileExists{figures/eval2_ablation.pdf}{\includegraphics[width=1\columnwidth]{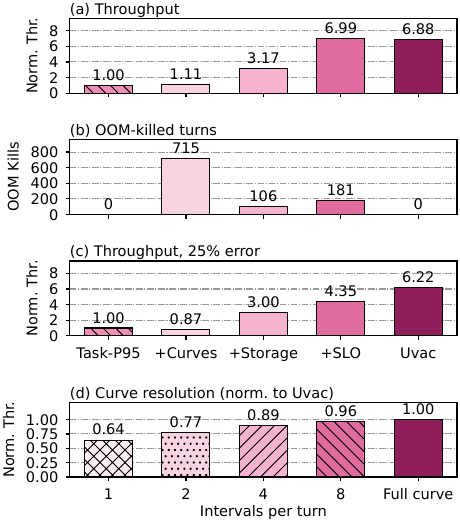}}{\fbox{\parbox[c][1.2in][c]{0.95\columnwidth}{\centering TODO: figures/eval2\_ablation.pdf}}}
  \caption{Ablation of \emph{\sys{}}'s techniques: (a) throughput, norm. to \emph{Task-P95}, (b) OOM-killed turns, (c) throughput with a 25\% error in the predictions, and (d) throughput with coarser Memory Curves, norm. to \emph{\sys{}}.}
  \label{fig:eval:ablation}
\end{figure}

\subsection{Contribution and Cost of Each Technique}
\label{sec:eval:ablation}
Fig.~\ref{fig:eval:ablation} starts from \emph{Task-P95} and adds \emph{\sys{}} techniques one by one.
\emph{+Curves} reserves the predicted Memory Curves in  Memory Ledgers, \emph{+Storage} moves sandboxes between turns
to shared storage, \emph{+SLO} schedules turns and cores by  deadlines, \emph{\sys{}} adds command
hints and safeguards.

\vspace{1pt}
\noindent\textbf{Throughput.}
Every technique improves throughput (Fig.~\ref{fig:eval:ablation}(a)).
Memory Curves let more turns share a worker, as turns rarely peak at the same time, shared storage frees
the memory that sessions retain between turns, and SLO-aware scheduling allocates resources by slack.
In succession, they improve throughput over \emph{Task-P95} by 1.1$\times$, 3.2$\times$, and 7.0$\times$.

\vspace{1pt}
\noindent\textbf{Execution reliability.}
These techniques rely on imperfect predictions.
Without command hints and safeguards, Memory Curves cause 715 OOM-killed turns, and the first three
techniques together cause 181 (Fig.~\ref{fig:eval:ablation}(b)).
Command hints and safeguards eliminate all of them at a cost of 2\% of throughput (6.88$\times$ over
\emph{Task-P95}).
With a 25\% prediction error, they improve throughput by 43\% and reduce the OOM kills from 1,233 to 46
(Fig.~\ref{fig:eval:ablation}(c)).
To isolate command hints, we add the safeguards one at a time.
Placing turns on the worker with the lowest predicted peak reduces the 181 kills to 177.
A live memory check, which stops admissions to workers whose measured memory exceeds their ledger, prevents
44 of them.
Command hints prevent 87 of the remaining 133, including all of them in ADE-bench, and headroom and OOM
recovery handle the last 46.
With a 25\% error, the live check prevents none of the kills, while command hints reduce them from 1,281
to 266.
Hence, command hints prevent most OOM kills, since they reveal a memory spike before it occurs, while the
live check reacts only after memory has grown.

\begin{table}[t]
  \centering
  \footnotesize
  \setlength{\tabcolsep}{2.6pt}
  \begin{tabular}{@{}llrrrrrr@{}}
    \toprule
     & & Raises & Live-check & Held & Re- & Latency & OOM kills \\
     & & [\% turns] & [\% turns] & [\% cmds] & starts & [\%] & with / w/o \\
    \midrule
    \multirow{5}{*}{\rotatebox{90}{No error}}
     & ADE      & 64.5 & 0     & 0    & 0  & 0    & 0 / 43 \\
     & TB       & 27.1 & 0     & 0    & 0  & 0    & 0 / 0 \\
     & SWE      & 58.1 & 0     & 0    & 0  & 0    & 0 / 2 \\
     & OSW      & 37.4 & 10.8  & 0.20 & 0  & 0.01 & 0 / 136 \\
     & $\tau$   & 2.2  & 0.04  & 0    & 0  & 0    & 0 / 0 \\
    \midrule
    \multirow{5}{*}{\rotatebox{90}{25\% error}}
     & ADE      & 64.2 & 0     & 0    & 0  & 0    & 0 / 35 \\
     & TB       & 27.4 & 0     & 0    & 0  & 0    & 0 / 0 \\
     & SWE      & 60.1 & 0     & 0    & 0  & 0    & 0 / 0 \\
     & OSW      & 77.3 & 27.3  & 2.17 & 39 & 0.20 & 46 / 1,354 \\
     & $\tau$   & 30.9 & 0.05  & 0    & 0  & 0    & 0 / 9 \\
    \bottomrule
  \end{tabular}
  \caption{Activity of \emph{\sys{}}'s command hints and safeguards, with no errors and with a 25\% prediction error.}
  \label{tab:eval:overheads}
\end{table}

\vspace{1pt}
\noindent\textbf{Cost of runtime safeguards.}
A held command delays its turn, and a restarted turn repeats its work.
Table~\ref{tab:eval:overheads} shows how often each mechanism acts at the maximum throughput.
The inexpensive mechanisms do most of the work.
Command hints raise the reservations of 27--65\% of the turns in every workload except $\tau$-bench (2.2\%),
and the live check delays 10.8\% of the OSWorld turns, by 2 seconds at the median.
Only OSWorld holds commands (0.20\% of them, for 2 seconds each), no turn restarts, and holds account for
at most 0.01\% of turn latency.
With a 25\% prediction error, \emph{\sys{}} holds 2.2\% of the OSWorld commands and restarts 39 turns, which
account for 0.2\% of turn latency, while without these mechanisms 94\% of the OSWorld turns are killed.
On average, command hints and safeguards cost 1.6\% of throughput.
The exception is Terminal-Bench (8.0\%), where the raised reservations and the 5\% headroom of the admission
limit admit fewer turns.

\vspace{1pt}
\noindent\textbf{Cost of moving idle sandboxes.}
Each idle sandbox moves 0.3--0.5~GB of memory in the container workloads and 4~GB in OSWorld. This
generates 3.5--14.1~Gb/s of traffic per worker, below its 25~Gb/s network.
Restoring a sandbox takes 0.3--0.6 seconds for a container and 4.2 seconds for a VM, and overlaps with the
LLM call that processes the next user query.
\emph{Task-P95+Suspend+SLO} moves the same data for each turn. Traffic grows only with the higher
throughput of \emph{\sys{}}.

\subsection{Prediction Accuracy and Sensitivity}
\label{sec:eval:sens}
\label{sec:eval:oracle}

\begin{figure}[t]
  \centering
  \IfFileExists{figures/eval2_accuracy.pdf}{\includegraphics[width=1\columnwidth]{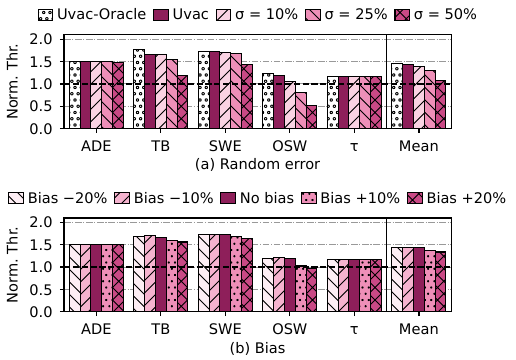}}{\fbox{\parbox[c][1.0in][c]{0.95\columnwidth}{\centering TODO: figures/eval2\_accuracy.pdf}}}
  \caption{Throughput under the 5$\times$ SLO with (a) a random error and (b) a bias in \emph{\sys{}}'s predictions, normalized to the strongest baseline of each workload.}
  \label{fig:eval:accuracy}
\end{figure}

\noindent\textbf{Oracle.}
\emph{\sys{}-Oracle} uses the same policy as \emph{\sys{}} but knows the exact memory demand of each turn.
\emph{\sys{}} attains within 6\% of its throughput in every
workload (Fig.~\ref{fig:eval:accuracy}(a)).
Thus, although agent executions deviate from earlier ones, the predictions of \emph{\sys{}}, together with
its command hints and safeguards, capture nearly all of the benefit of perfect predictions.

\vspace{1pt}
\noindent\textbf{Prediction accuracy.}
We add a relative error, drawn from a normal distribution with standard deviation $\sigma$, to the predicted
memory and duration of every turn.
With $\sigma$ of 10\%, 25\%, and 50\%, \emph{\sys{}} outperforms the strongest baseline by 39\%, 29\%, and 8\%
(Fig.~\ref{fig:eval:accuracy}(a)).
\color{black}OSWorld is the only exception, 
as a
worker hosts only few VMs due to their large footprints. 
With a bias of $-20\%$ or $-10\%$ (Fig.~\ref{fig:eval:accuracy}(b)), the gain stays at 44\%, as command
hints and safeguards absorb the missing memory.
Overprediction costs more. A bias of $+10\%$ and $+20\%$ lowers the gain to 37\% and 34\%, since
\emph{\sys{}} reserves memory that turns do not use.

\vspace{1pt}
\noindent\textbf{Memory Curve granularity.}
We replace the curve of each turn with equal time intervals, each reserving the predicted peak of its
interval.
With 1, 2, 4, and 8 intervals, \emph{\sys{}} attains 0.64$\times$, 0.77$\times$, 0.89$\times$, and
0.96$\times$ the throughput of the full curve (Fig.~\ref{fig:eval:ablation}(d)), since coarse curves
reserve memory that turns use only briefly.

\begin{figure}[t]
  \centering
  \IfFileExists{figures/eval2_memory.pdf}{\includegraphics[width=1\columnwidth]{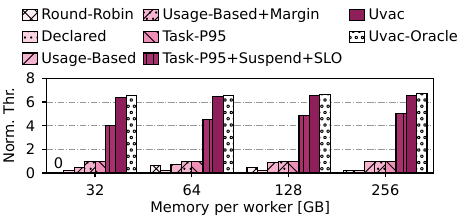}}{\fbox{\parbox[c][1.0in][c]{0.95\columnwidth}{\centering TODO: figures/eval2\_memory.pdf}}}
  \caption{Mean throughput under the 5$\times$ SLO, normalized to \emph{Task-P95}, with different amounts of memory per worker.}
  \label{fig:eval:memory}
\end{figure}

\vspace{1pt}
\noindent\textbf{Memory per worker.}
Fig.~\ref{fig:eval:memory} varies the memory per worker from 32 to 256~GB.
\emph{\sys{}} improves throughput over \emph{Task-P95} by 6.41--6.53$\times$, and its gain over
\emph{Task-P95+Suspend+SLO} grows from 29\% with 256~GB to 58\% with 32~GB, since Memory Curves matter most
when memory is scarce.
Scarce memory hurts the baselines that ignore future demand the most.
With 32~GB, \emph{Round-Robin} kills 712 to 9,767 turns per workload and completes almost no turns within
the SLO, and the gain of \emph{\sys{}} over \emph{Usage-Based} grows to 13.1$\times$, from 7.0$\times$ with
256~GB.

\begin{figure}[t]
  \centering
  \IfFileExists{figures/eval2_slo.pdf}{\includegraphics[width=1\columnwidth]{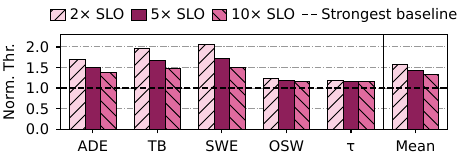}}{\fbox{\parbox[c][1.0in][c]{0.95\columnwidth}{\centering TODO: figures/eval2\_slo.pdf}}}
  \caption{Throughput under the 2$\times$, 5$\times$, and 10$\times$ SLOs, normalized to the strongest baseline of each workload.}
  \label{fig:eval:slo}
\end{figure}

\vspace{1pt}
\noindent\textbf{Latency SLOs.}
Under the 2$\times$, 5$\times$, and 10$\times$ SLOs (Fig.~\ref{fig:eval:slo}), \emph{\sys{}} outperforms the
strongest baseline by 58\%, 43\%, and 33\% on average.
Under tight SLOs, turns cannot wait long for memory, so throughput depends on how many turns run
concurrently, which Memory Curves increase.

\begin{table}[t]
  \centering
  \footnotesize
  \setlength{\tabcolsep}{2.5pt}
  \begin{tabular}{@{}lrrrrrrrrrr@{}}
    \toprule
    Idle [s]    & 30   & 60   & 90   & 120  & 150  & 180  & \textbf{240}  & 300  & 420  & 600  \\
    \midrule
    Norm. thr.  & 2.02 & 1.69 & 1.59 & 1.57 & 1.55 & 1.49 & \textbf{1.43} & 1.42 & 1.39 & 1.37 \\
    \bottomrule
  \end{tabular}
  \caption{Throughput of \emph{\sys{}} normalized to \emph{Task-P95+Suspend+SLO}, as the mean
  user idle time between turns varies. Geometric mean across workloads.}
  \label{tab:eval:idle}
\end{table}

\vspace{1pt}
\noindent\textbf{User idle time.}
Table~\ref{tab:eval:idle} varies the idle time between turns 30--600 seconds, drawing each idle
time within $\pm$25\% of the mean.
\emph{\sys{}} outperforms \emph{Task-P95+Suspend+SLO} at every idle time, by 37\% with 600 seconds and by
2.02$\times$ with 30 seconds.
With short idle times, the idle timeout and the transfer to shared storage take a larger fraction of the
time between turns.
Until the transfer completes, baseline reserves the peak memory of the preceding turn, while
\emph{\sys{}} reserves only the memory preceding turn ended with.

\vspace{1pt}
\noindent\textbf{Unseen tasks and domains.}
In all experiments so far, no system has seen the execution that it schedules.
We also remove more data from the predictors of all systems.
\emph{Unseen task} removes every execution of the task, so predictions come from other tasks of the same
domain, e.g., same code repository in SWE-bench.
\emph{Unseen domain} removes every task of the domain.
We measure that \emph{\sys{}} outperforms \emph{Task-P95+Suspend+SLO} by 58\% and 38\%, respectively, with no
OOM kills.
Without a task's history, the baseline reserves the P95 peak of other tasks in every turn, while \emph{\sys{}} uses the Memory Curve of turns similar to the session's previous turn.
With unseen domains, the command table loses its domain-specific entries, and the gain shrinks.
Overall, history of a task and of similar tasks helps \emph{\sys{}}, but even without it, \emph{\sys{}}
outperforms the strongest baseline.

\vspace{1pt}
\noindent\textbf{Summary.}
The benefits of \emph{\sys{}} diminish under large prediction errors, overprediction, ample memory, and loose
SLOs, and for workloads whose memory doesn't vary much over a turn.
Even then, it outperforms the strongest baseline in all cases except OSWorld with
$\sigma \geq 25\%$ or a $+20\%$ bias.

\vspace{-2mm}
\subsection{Scalability}
\label{sec:eval:scale}
\vspace{-1mm}

\begin{figure}[t]
  \centering
  \IfFileExists{figures/eval2_workers.pdf}{\includegraphics[width=\columnwidth]{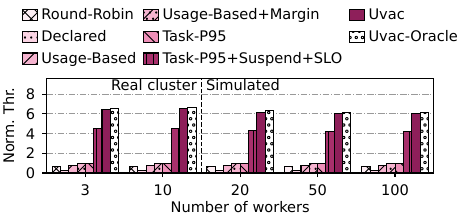}}{\fbox{\parbox[c][1.0in][c]{0.95\columnwidth}{\centering TODO: figures/eval2\_workers.pdf}}}
  \caption{Mean throughput under the 5$\times$ SLO, normalized to \emph{Task-P95}, as the number of workers grows. Clusters with more than ten workers are simulated.}
  \label{fig:eval:workers}
\end{figure}

Fig.~\ref{fig:eval:workers} scales the cluster from 3 to 100 workers at a constant load per worker.
The results with 3 and 10 workers are measured on our cluster, and the larger clusters are simulated.
\emph{\sys{}} improves throughput over \emph{Task-P95} by 6.45$\times$ and 6.51$\times$ with 3 and 10
workers, and by 5.99--6.18$\times$ with 20 to 100 workers.
It outperforms \emph{Task-P95+Suspend+SLO} by 43\% at every cluster size and stays within 2\% of
\emph{\sys{}-Oracle}.
Since the storage traffic per worker stays constant, the shared storage must scale its aggregate bandwidth
with the number of workers, as distributed file systems do.

\section{Related Work}
\label{sec:related}
\vspace{1pt}
\textbf{Resource Management for AI Agents.}
Murakkab~\cite{murakkab} profiles agent workflows to allocate resources, Agentix~\cite{agentix} and
ThunderAgent~\cite{thunderagent} exploit program structure, and TAO~\cite{tao} schedules agent sessions
across GPUs.
Other works coordinate LLM inference with tool execution, predict execution phases, or characterize agentic
workloads~\cite{sutradhara,mars,infercept,continuum,astraea,paste,agentsysbench}.
These schemes target LLM serving. 
AgentCgroup~\cite{agentcgroup} characterizes coding-agent sandboxes and reacts to tool-driven memory
fluctuations in a machine, and SpecBox~\cite{specbox} predicts sandbox use to reduce provisioning overhead.
In contrast, \sys packs persistent sandboxes across a cluster by their Memory Curves, and uses the next
command to revise its reservations before a memory spike occurs.

\vspace{1pt}
\noindent\textbf{Cluster Scheduling.}
Cluster managers~\cite{borg,omega,firmament,sparrow,tarcil} allocate and place resources, and
Paragon~\cite{paragon}, Quasar~\cite{quasar}, Autopilot~\cite{autopilot}, and Resource
Central~\cite{resourcecentral} use workload characterization or history to size jobs.
Single resource reservations cannot capture the temporal sharing opportunities of agent sandboxes.
Coach~\cite{coach}, Take it to the Limit~\cite{takeittothelimit}, and SmoothOperator~\cite{smoothoperator}
exploit complementary demands to oversubscribe resources.
\sys introduces Memory Curves as a scheduling abstraction for agent turns and exploits
agent-revealed commands to anticipate resource demands before they materialize.
Unlike latency-aware schedulers~\cite{heracles,shinjuku,orion},
\sys exploits intermittent tool execution to share CPU
resources while meeting turn-level SLOs.

\vspace{1pt}
\noindent\textbf{Sandboxes and Serverless Computing.}
Firecracker~\cite{firecracker}, SAND~\cite{sand}, SOCK~\cite{sock}, Catalyzer~\cite{catalyzer},
SEUSS~\cite{seuss}, and AFaaS~\cite{afaas} reduce startup costs, and MXFaaS~\cite{mxfaas} and other
systems~\cite{faasm,boki,nightcore} share or manage state across invocations.
REAP~\cite{reap}, FaaSnap~\cite{faasnap}, Spice~\cite{spice}, Memory-Harvesting VMs~\cite{mhvm},
Infiniswap~\cite{infiniswap}, Leap~\cite{leap}, and Squeezy~\cite{squeezy} reduce the cost of snapshots or reclaim memory.
\sys can use these mechanisms to move idle sandboxes, and decides how stateful sandboxes share machines
over time.

\vspace{1pt}
\noindent\textbf{Agent Sandbox Memory Management.}
Concurrent work reduces memory footprint of sandboxes: AgentZip~\cite{agentzip} compresses memory shared
across sandboxes, TideSand~\cite{tidesand} swaps memory on LLM waits, and Ambar~\cite{ambar} manages idle
memory within a worker.
\sys can integrate these schemes, and decides when and where turns run in cluster.

\section{Conclusion}
\label{sec:conclusion}
AI agents combine long-lived state with intermittent execution and time-varying resource demands.
We presented \sys, a cluster scheduler that densely packs agent sandboxes by predicting their memory demand
over time, adapts to mispredictions with upcoming commands and live measurements, reclaims memory between
turns, and schedules CPU by  SLOs.
On agent workloads, \sys improves throughput under SLOs by 43\% over the strongest baseline.

\bibliographystyle{plain}
\bibliography{refs}

\end{document}